# Elucidating Bulk and Interfacial Recombination Losses in Perovskite Solar Cells Using Spatial External Luminescence Efficiency

Mor Fiegenbaum-Raz[a], Tamir Yeshurun[a], Stav Rahmany[b], Tal Binyamin[b], Lioz Etgar[b] and Gideon Segev[a]

[a] School of Electrical Engineering, Tel Aviv University, Tel Aviv, Israel

[b] The Hebrew University of Jerusalem, Institute of Chemistry, The Center for Nanoscience and Nanotechnology, Casali Center for Applied Chemistry, Jerusalem

## Abstract

Metal-halide perovskite solar cells have emerged as promising candidates for next-generation photovoltaic technologies, yet nonradiative recombination continues to limit their open-circuit voltage and power conversion efficiency. Improving device performance requires identifying where they originate, particularly within the absorber bulk and at interfaces with charge-transport layers. However, conventional luminescence measurements provide an integrated response from the entire device, making it difficult to distinguish between different sources of recombination losses. Here, we introduce spatial external luminescence efficiency (SELE) analysis as a nondestructive approach for investigating the spatial origin of luminescence losses in multilayer perovskite solar cells. By combining wavelength-dependent luminescence measurements with optical modeling, we extract the depth-dependent contribution of different regions within the device to its external photoluminescence emission. The extracted profiles reveal differences in bulk luminescence efficiency and interfacial losses between nominally similar devices, highlighting the importance of the perovskite/PEDOT:PSS interface. Furthermore, the distinct SELE behavior at the electron- and hole-selective interfaces demonstrates how SELE analysis can probe interface selectivity for carrier extraction. Comparing devices with and without a PCBM electron-transport layer reveals strong luminescence quenching throughout the absorber, consistent with efficient carrier transport across the perovskite thickness. These findings establish SELE as a tool for identifying performance-limiting regions and understanding the interplay between recombination, carrier transport, and interfacial properties in perovskite solar cells.

# Introduction

Metal-halide perovskite solar cells (PSCs) have emerged as promising photovoltaic devices due to their strong optical absorption, tunable band gaps, relatively long carrier diffusion lengths, and compatibility with low-temperature processing.[1,2] Their rapidly improving efficiencies and suitability for tandem architectures have further increased interest in this material system.[3] However, non-radiative recombination in the perovskite bulk and, in particular, at the interfaces with the charge-transport layers remains an important source of loss in open-circuit-voltage.[4–6] Identifying whether these losses originate in the absorber bulk or at specific interfaces is therefore essential for understanding device performance and guiding further optimization.

A wide range of electrical and optical techniques is used to investigate charge transport and recombination in PSCs, including current–voltage and external quantum efficiency measurements, steady-state and time-resolved photoluminescence, and photoluminescence quantum yield measurements. While these techniques provide valuable information on overall device behavior, their conventional implementations generally do not resolve the origin of the measured response as a function of depth. Depth-dependent information has been obtained using optical approaches such as two-photon confocal photoluminescence microscopy and excitation-wavelength-dependent photoluminescence.[7,8] Cross-sectional electron-beam-induced current measurements also provide depth resolution, but require destructive sample preparation and yield a response that is inherently influenced by the exposed surface. .[9] Thus, it remains challenging to resolve recombination and carrier transport as a function of depth in complete devices using non-destructive measurements.

The spatial collection efficiency (SCE) is defined as the probability for charge carriers that are photogenerated at a given depth to contribute to the measured currents. SCE analysis has been applied to perovskite solar cells to resolve depth-dependent carrier-collection losses.[10] Since the SCE provides spatial information on carrier collection, it maps losses limiting the short-circuit current density ($J_{sc}$). As such, can provide little insights into the recombination losses associated limiting the open circuit voltage, $V_{oc}$.

Luminescence measurements are widely used for investigating recombination losses because external luminescence efficiency (ELE) is directly related to the loss in open-circuit-voltage.[11–13] However, conventional ELE measurements provides an integrated response from the entire device and therefore cannot identify the spatial origin of luminescence losses or distinguish between bulk and interfacial recombination.

Recently, Yeshurun et al.[13] introduced the spatial external luminescence efficiency (SELE), defined as the probability that a photon absorbed at a given depth contributes to the externally measured luminescence. The wavelength-dependent ELE can be expressed as:

$$ELE(\lambda_{in}) = \frac{1}{\phi_{abs}(\lambda_{in})} \int G(x, \lambda_{in})\, SELE(x)\, dx \tag{1}$$

Where $\phi_{abs}$ is the absorbed photon flux, $G(x, \lambda_{\text{in}})$ is the optical generation profile at excitation wavelength $\lambda_{in}$, and $SELE(x)$ represents the local probability of an absorbed photon contributing to the externally emitted luminescence. By measuring ELE as a function of excitation wavelength and modeling the corresponding optical generation profiles, the spatial SELE profile can therefore be extracted. The method was previously demonstrated on GaAs wafers, where the extracted SELE profiles were shown to be sensitive to bulk carrier lifetime, surface recombination, and self-absorption.

Here, we extend the SELE methodology to multilayer perovskite solar cells by combining wavelength-dependent ELE measurements with detailed optical modeling of the complete device stack. The extracted SELE profiles reveal spatial variations in luminescence efficiency across the perovskite absorber and its interfaces, enabling bulk and interfacial losses to be distinguished. Comparison of nominally similar devices reveals differences in both bulk recombination and recombination near the perovskite/PEDOT interface. Furthermore, the addition of a PCBM electron-transport layer strongly suppresses the ELE while producing a nearly uniform reduction in SELE throughout the perovskite layer, indicating efficient carrier extraction over distances comparable to the absorber thickness. Together, these results demonstrate that SELE can quantify transport and losses near surfaces, identify the spatial origin of performance variations and probe recombination and carrier-transport processes in complete thin-film photovoltaic structures using a non-destructive optical measurement.

## *Methods*

### *Samples preparation*

### Perovskite solution

$PbBr_2$ (99.9%, Sigma-Aldrich), $PbI_2$ (99.9%, TCI), FAI (Greatcell), and CsI (99%, Sigma-Aldrich) were weighed into a vial to prepare a $FA_{0.8}Cs_{0.2}Pb(I_{0.8}Br_{0.2})_3$ perovskite precursor solution. The precursors were dissolved in a 4:1 mixture of DMF:DMSO to achieve a final concentration of 1.2 M in 2 mL of solvent. The solution was then heated to 60 °C and stirred overnight to ensure complete dissolution.

### Film fabrication

Indium tin oxide (ITO) conductive glass substrates (15 Ω/sq, Automatic Research) were cleaned in a four-step sonication process: sequentially in 2% Hellmanex solution, deionized water, acetone, and isopropanol. A 160 μL layer of PEDOT:PSS (Al 4083, Ossila) was then spin-coated onto the ITO at 3000 rpm for 30 s and annealed at 140 °C for 20 min. Subsequent processing was carried out in a nitrogen-filled glovebox. The perovskite layer was deposited by spin coating at 3000, 5000, or 6000 rpm (for different thicknesses) for 35 s, followed by anti-solvent quenching with chlorobenzene (CB), and annealing at 100 °C for 1 h. A PCBM solution (30 mg/mL in CB, 99%, Ossila) was then spin-coated on top of the perovskite at 2000 rpm for 35 s and annealed at 100 °C for 10 min.

## *PL and ELE measurements*

Incident-wavelength-dependent external luminescence efficiency (ELE) measurements were conducted following the setup described by Yeshurun et al.[14] In this setup the sample was placed in a Linkam environmental cell purged with nitrogen to provide a controlled atmosphere, preventing degradation of the perovskite device during the measurements. The excitation light from a 75 W ozone-free Xe lamp (Horiba tunable source) was passed through a monochromator to select the desired incident wavelength and focused onto a 4 mm × 4 mm spot on the side port of an integrating sphere (Labsphere RTC-060-SL). The sphere collected the emitted photoluminescence photons, which were then passed through a long pass filter (Hoya IR80) and guided via an optical fiber (Thorlabs FG910LEC) to a spectrometer (Avantes Avaspec-ULS2048X64TEC-EVO) for analysis. Figure 1 shows a photograph of a sample in the Linkam cell (a), a photograph of the Linkam cell mounted on the integrating sphere (b), and a schematic of the experimental setup.

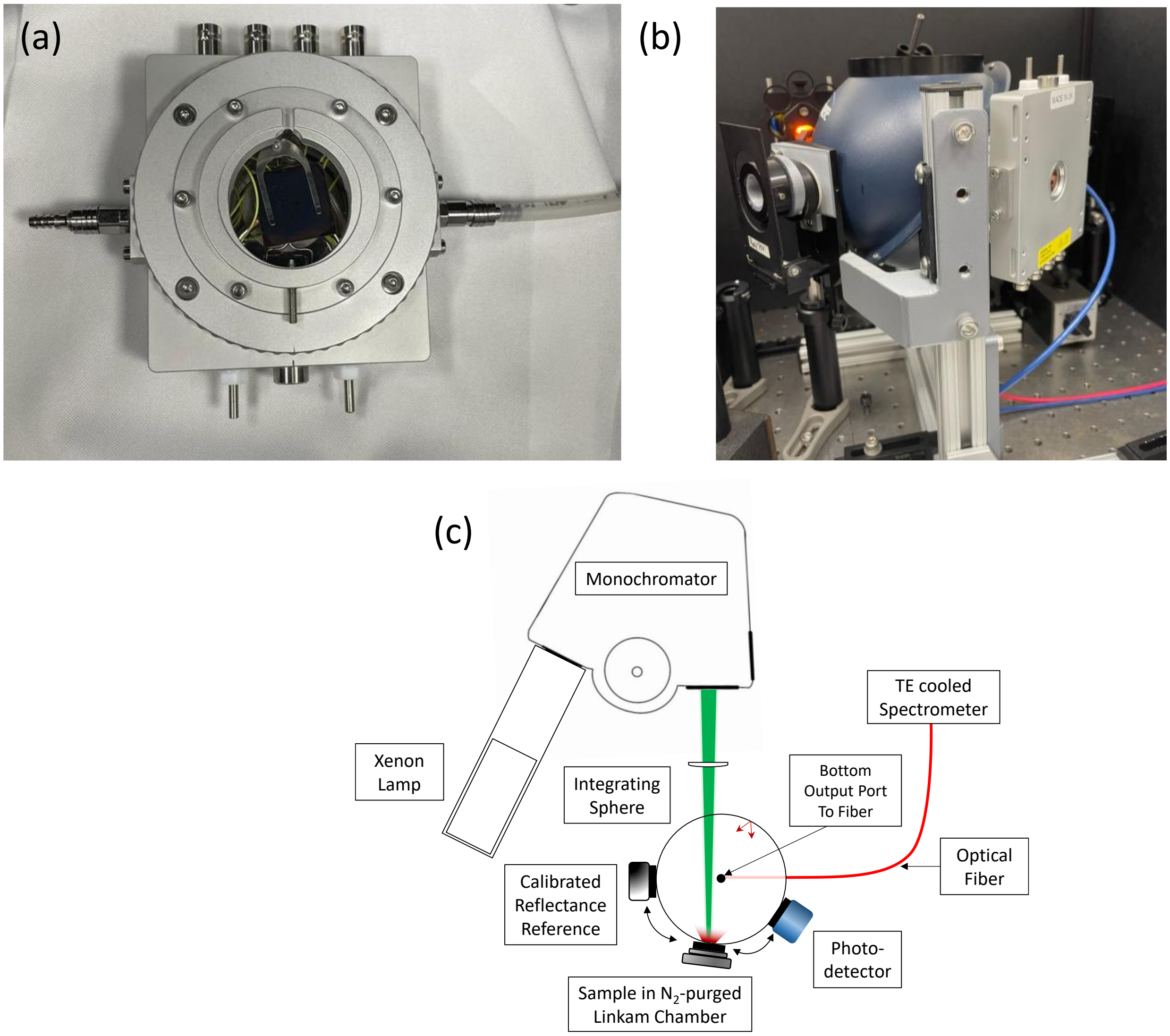

*Figure 1- (a) A photograph of the Linkam environmental cell used for ELE measurements, (b) the chamber mounted on the integrating sphere of the ELE measurement setup, (c) An illustration of the incident wavelength-dependent PL measurements setup using an integrating sphere. The photodetector and reflectance standard are used for incident photon-flux measurements and calibration*

Reliable extraction of the SELE profile requires repeatable ELE measurements. Under continuous illumination, enhanced ionic transport and redistribution in mixed-halide perovskites can induce compositional changes, including light-induced halide segregation, resulting in time-dependent changes in the photoluminescence (PL) response.[15,16] To ensure stable and reproducible photoluminescence (PL) measurements from perovskite solar cells, a dedicated photoluminescence measurement protocol employing constant light-bias illumination was implemented. The resulting ELE data exhibited high repeatability, enabling robust SELE extraction. Details of the measurement protocol and quantitative evaluation of reproducibility are provided in Supporting Information Section S1.

The ELE is calculated by dividing the incident-wavelength dependent photoluminescence photon flux by the incident flux:

$$ELE(\lambda_{in}) = \frac{1}{\phi_0(\lambda_{in})(1 - R(\lambda_{in}) - T(\lambda_{in}))} \int \Phi_{out}(\lambda_{\mathrm{PL}}, \lambda_{in}) d\lambda_{PL} \tag{2}$$

Where $\Phi_{out}(\lambda_{\mathrm{PL}}, \lambda_{in})$, is the emitted PL spectrum in response to a monochromatic illumination at wavelength $\lambda_{in}$, $R(\lambda_{in})$ and $T(\lambda_{in})$ are the sample reflection and transmission respectively. The incident photon flux, $\phi_0(\lambda_{in})$, was measured using a calibrated detector (Newport 818-UV/DB) that was placed on the sphere’s sample port. The calibration of the system transfer function, which correlates between the spectrometer counts and the PL photon flux from the sample was performed using NIST traceable calibrated diffuse reflectance standards (Labsphere).[17]

### *Optical generation profile calculation*

Figure 2 summarizes the optical characterization and modeling workflow used in this study. Spectroscopic ellipsometry was first used to determine the optical constants and layer thicknesses of the individual layers. Reflection and transmission measurements were subsequently used to independently validate the optical model, while allowing refinement of the layer thicknesses to account for differences in the sample area probed by the two techniques. Finally, the validated optical constants and refined layer thicknesses were implemented in GenPro4 to calculate the optical response and spatial photogeneration profile of the complete device.

The complex refractive indexes of all layers were extracted over the relevant wavelength range from spectroscopic ellipsometry measurements with a J.A. Woollam M-2000 DI ellipsometer and analyzed using WVASE software. The ellipsometric data were fitted using optical models that account for the thickness and surface roughness of each layer.

To independently determine the optical properties of each layer and reduce overfitting, five sample stacks were characterized sequentially: (1) Glass, (2) Glass/ITO, (3) Glass/ITO/PEDOT:PSS, (4)Glass/ITO/PEDOT:PSS/Perovskite, (5) Glass/ITO/PEDOT:PSS/Perovskite/PCBM.

For each sample, only the optical constants of the topmost layer were fitted, while those of the underlying layers were fixed based on the preceding characterization. The thickness and surface roughness of the individual layers were allowed to vary during fitting.

Reflection and transmission spectra were subsequently measured using a Cary-5000 UV-Vis-NIR spectrophotometer (UMA configuration, 8° incidence), primarily to independently validate the optical constants obtained from ellipsometry. The optical constants obtained from ellipsometry measurements were inserted into GenPro4 to calculate the reflection and transmission spectra. Since the R/T measurements probe a larger sample area than ellipsometry, they may sample a slightly different average layer thickness. Therefore, the optical constants were kept fixed while the layer thicknesses were allowed to vary during fitting of the calculated spectra to the measured R/T spectra. The resulting agreement between the calculated and measured spectra provided an independent validation of the extracted optical constants and the multilayer optical model.

Finally, the optical constants obtained from ellipsometry and the layer thicknesses determined from the reflection and transmission measurements fitting were used as inputs to the GenPro4 optical simulator. Using this framework, the device reflectance, transmittance, and the spatial photogeneration profile were calculated for each incident wavelength. GenPro4 accounts for optical interference in coherent thin-film layers, while light propagation through optically thick layers is calculated without interference effects.[18]

The optical response of surface roughness was modeled using the Bruggeman effective medium approximation. [19] The roughness layer was represented as an effective medium composed of 50% void and 50% of the adjacent perovskite or PCBM material, using the optical constants determined for the corresponding bulk layer.

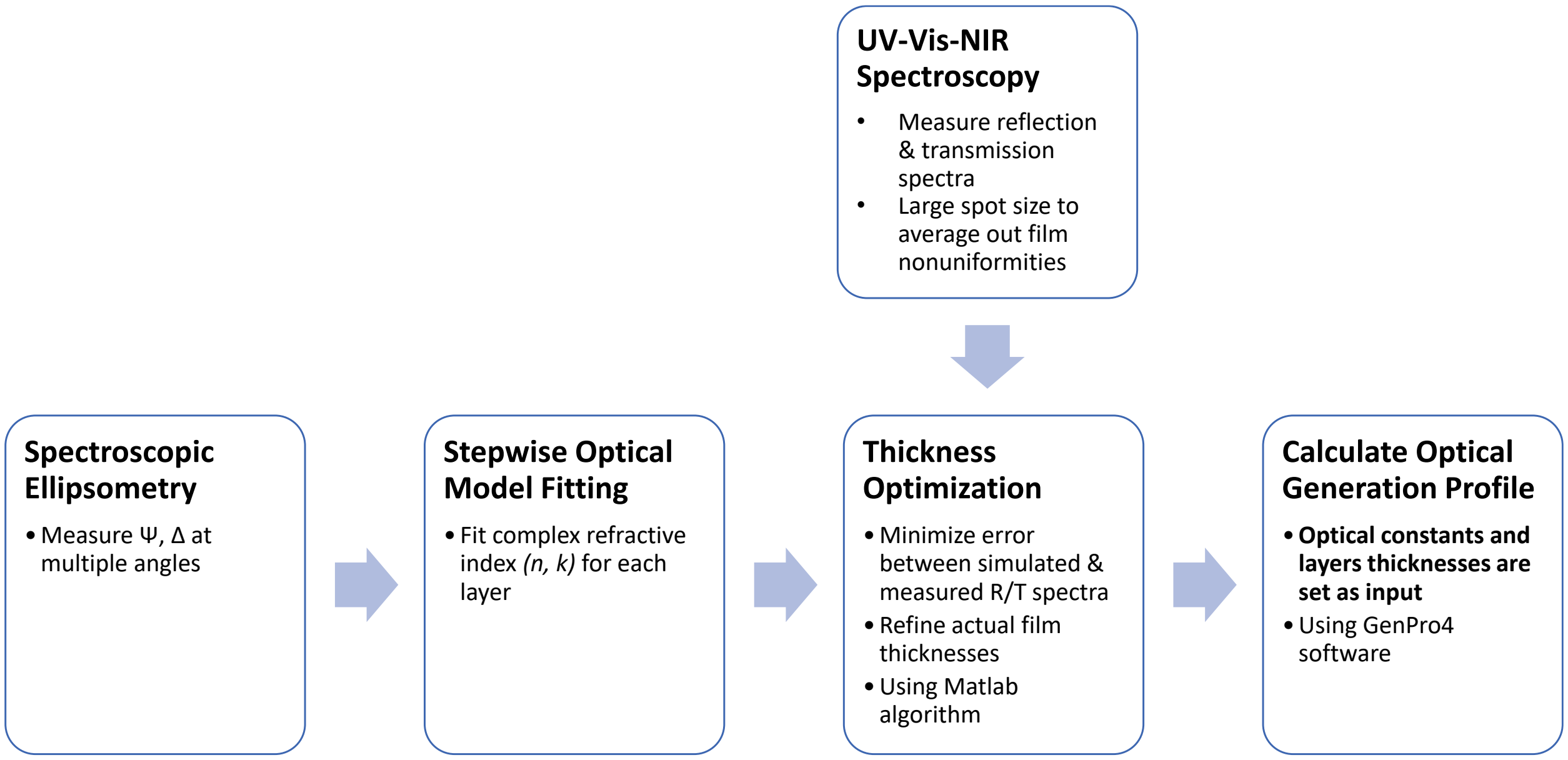

*Figure 2 - Optical modelling workflow*

## *SELE extraction*

The SELE extraction in this study follows the method proposed by Yeshurun et. Al (2024).[14] First Eq. (1) is discretized:

$$\bar{\eta}_{ext}(\lambda_{in}) = \frac{1}{\bar{\phi}_{abs}(\lambda_{in})} \Delta\bar{\bar{G}}(\lambda_{in}, z_i)\bar{S}(z_i) \tag{3}$$

Each element of the optical generation matrix, $\Delta\bar{\bar{G}}(\lambda_{in}, z_i)$ is the number of photons absorbed per second within the spatial element at depth $z_i$, under monochromatic illumination at wavelength $\lambda_{in}$. $S(z_i)$ is the unknown SELE vector. The SELE profile was extracted from Eq. (3), using a combination of non-negative least squares (NNLS) and Tikhonov regularization, following the regularization framework previously applied to the extraction of spatial collection efficiency (SCE).[20–22]

The extraction of the SELE from Eq. (3) is inherently ill-posed problem due to the mathematical structure of the optical generation matrix. Consequently, multiple SELE profiles may reproduce the measured ELE spectrum with similar numerical accuracy, including solutions that are not physically meaningful. Additional physical constraints are therefore required to restrict the solution space and obtain a physically meaningful SELE profile. The extracted SELE profile is obtained by solving a minimalization problem:

$$\min_{\bar{S}(z_i) \geq 0} \left\{ \left\| \frac{\Delta \bar{\bar{G}}(\lambda_{in}, z_i) \bar{S}(z_i)}{\bar{\phi}_{abs}(\lambda_{in})} - \bar{\eta}_{ext}(\lambda_{in}) \right\|_2^2 + \kappa^2 \left\| L \left( \bar{S}(z_i) \right) \right\|_2^2 \right\} \tag{4}$$

The first term minimizes the reconstruction error between the measured and reconstructed ELE spectra, while the second term constrains the spatial behavior of the solution through the regularization operator $L$. In this work, $L$ was chosen as a finite-difference approximation of the second spatial derivative of the SELE profile. This choice penalizes solutions with large spatial curvature, thereby suppressing nonphysical oscillations and favoring smooth SELE profiles. The regularization parameter $\kappa$ controls the balance between accurate reproduction of the experimental data and smoothness of the extracted solution.

Unlike standard least-squares minimization, the NNLS formulation constrains all elements of the SELE vector to remain non-negative $\bar{S}(z_i) \geq 0$, consistent with its physical interpretation as a spatial probability. This constrain also suppresses non-physical positive-negative oscillations that could otherwise reproduce the measured ELE spectrum while yielding non-physical SELE profile.

The minimization problem was solved through the regularized normal equations:

$$\left( \Delta \bar{\bar{G}}^T \Delta \bar{\bar{G}} + \kappa^2 L^T L \right) \bar{S} = \Delta \bar{\bar{G}}^T \bar{\eta}_{ext} \tag{5}$$

Subject to the non-negativity constraints, $\bar{S} \geq 0$.

The sensitivity of the extracted SELE profile to different spatial mesh densities, mesh distributions, and regularization parameters was evaluated separately and is detailed in Section SI2.

## *Results and Discussion*

### *Spectroscopic Ellipsometry*

The glass substrate dielectric function was modeled using a Gen-Osc model consisting of two Gaussians. The optical properties of the ITO layer were modeled using a Gen-Osc model consisting of one Tauc-Lorentz and a gradual rho-tau Drude function, reflecting the depth-dependent carrier concentration and microstructure commonly observed in sputtered ITO films.[23] The PEDOT:PSS layer was modeled using a rho-tau Drude function. The Perovskite film was modeled by a Gen-Osc formulation with seven Tauc–Lorentz and Gaussian oscillators.[24] The ETL layer was modeled by a Gen-Osc model, consisting of five Gaussians.[25]

Figure 3 displays the extracted dispersion spectra of the real (n) and imaginary (k) components for the different layers of the device.

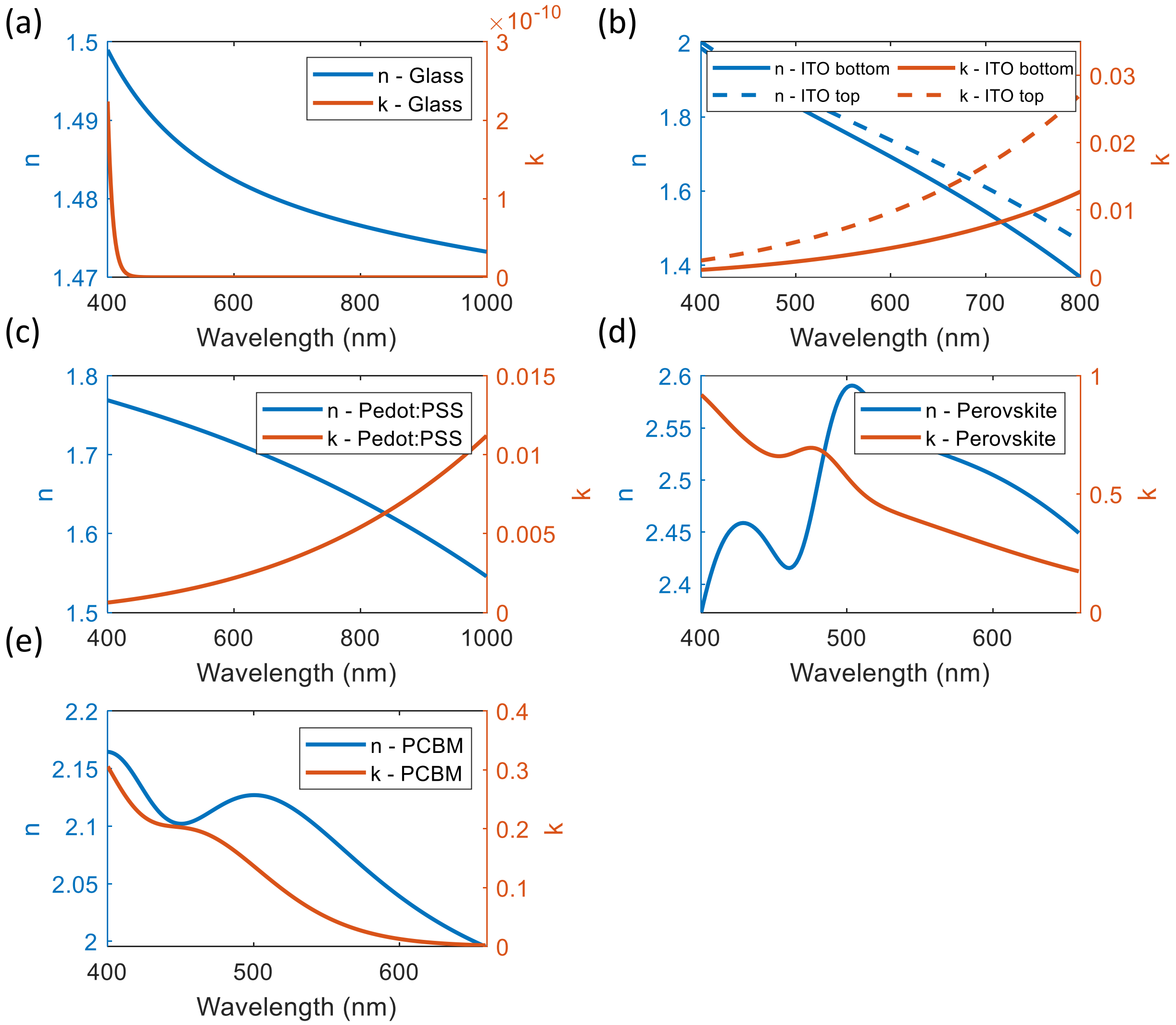

*Figure 3 - Optical constants of all 5 layers: (a)Glass (b)ITO (c)Pedot:PSS, (d)Perovskite (e)PCBM, modelled using Ellipsometry measurements*

## *Optical model validation*

To validate the optical constants extracted from spectroscopic ellipsometry, the reflectance, and transmittance spectra of each sample were independently measured and compared with optical simulations based on the extracted n and k values. Figure 4 shows close agreement between the measured and simulated spectra across all samples, confirming the accuracy of the optical models used in this work. The main deviations appear near the absorption edge of the perovskite layer, where small discrepancies between measured and simulated spectra are observed. Similar deviations near the band gap have been previously reported and are commonly attributed to the strong sensitivity of the absorption edge to band-tail states, microstructural inhomogeneity, and crystalline disorder in polycrystalline perovskite films[26–28], effects that are difficult to fully capture using effective-medium optical models.

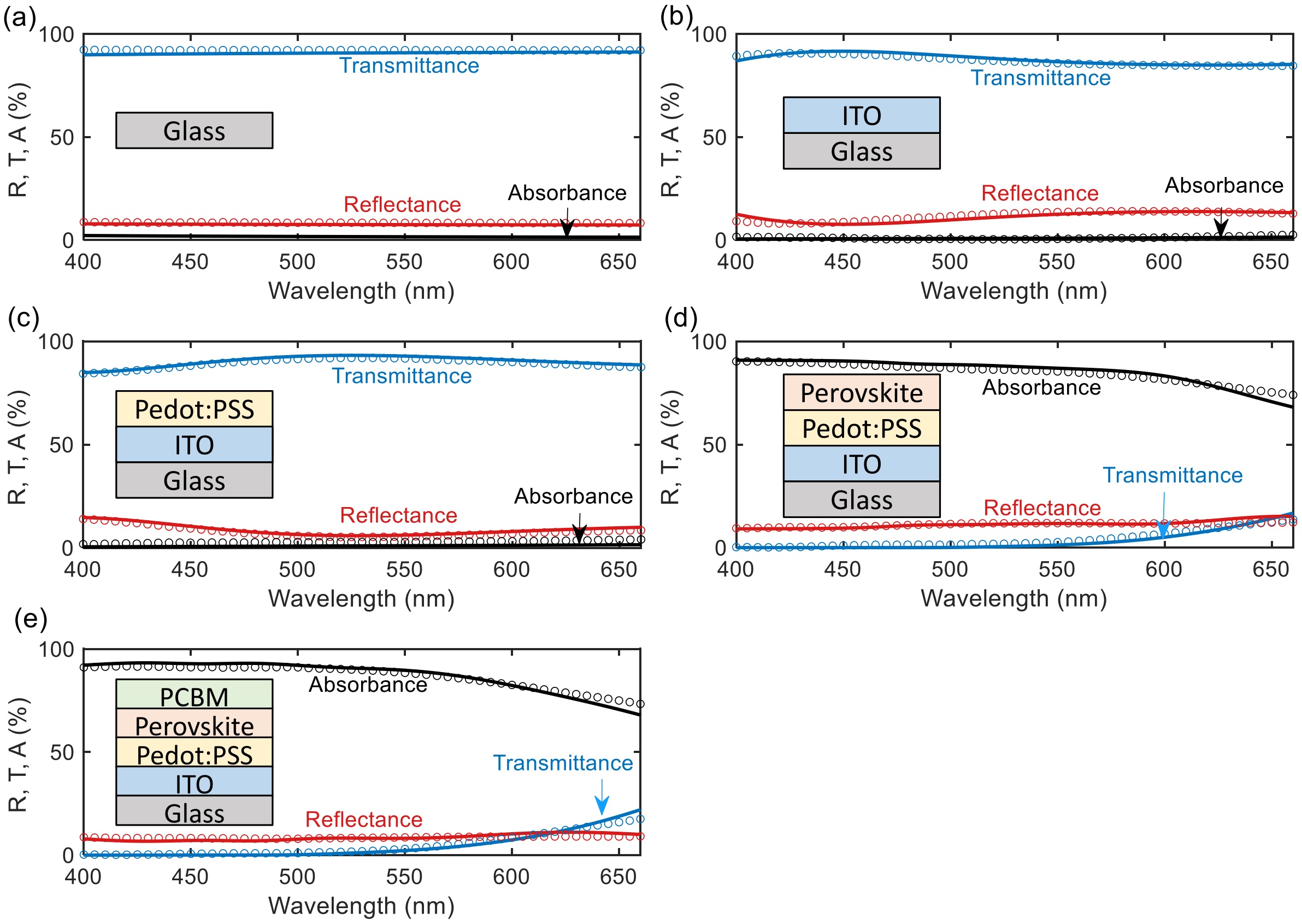

*Figure 4 - Measured and simulated reflectance (R), transmittance (T), and absorbance (A) spectra for (a) glass, (b) glass/ITO, (c) glass/ITO/PEDOT:PSS, (d) glass/ITO/PEDOT:PSS/perovskite, and (e) glass/ITO/PEDOT:PSS/perovskite/PCBM. Solid lines and markers represent the simulated and measured spectra, respectively.*

Table 1 summarizes the structures of the samples analyzed in this study, together with the layer thicknesses extracted from the optical characterization process.

*Table 1 - Sample structures and corresponding layer thicknesses determined from the optical characterization and modelling*

| Sample | Glass (mm) | ITO (nm) | PEDOT:PSS (nm) | Perovskite (nm) | PCBM (nm) | Roughness (nm) |
| --- | --- | --- | --- | --- | --- | --- |
| **Optical stack 1** | 1 | - | - | - | - | - |
| **Optical stack 2** | 1 | 117 | - | - | - | - |
| **Optical stack 3** | 1 | 117 | 37 | - | - | 28 |
| **Device A** | 1 | 117 | 28 | 306 | 35 | 11 |
| **Device B** | 1 | 117 | 12 | 284 | 33 | 26 |
| **Device C (ETL- free device)** | 1 | 117 | 37 | 270 | - | 15 |

### *Modeling the optical generation profile*

Using the extracted optical constants and refined layer thicknesses as described in the methods section, the depth-dependent optical generation profiles were calculated for each incident wavelength. Figure 5 shows the optical generation profiles of device B.

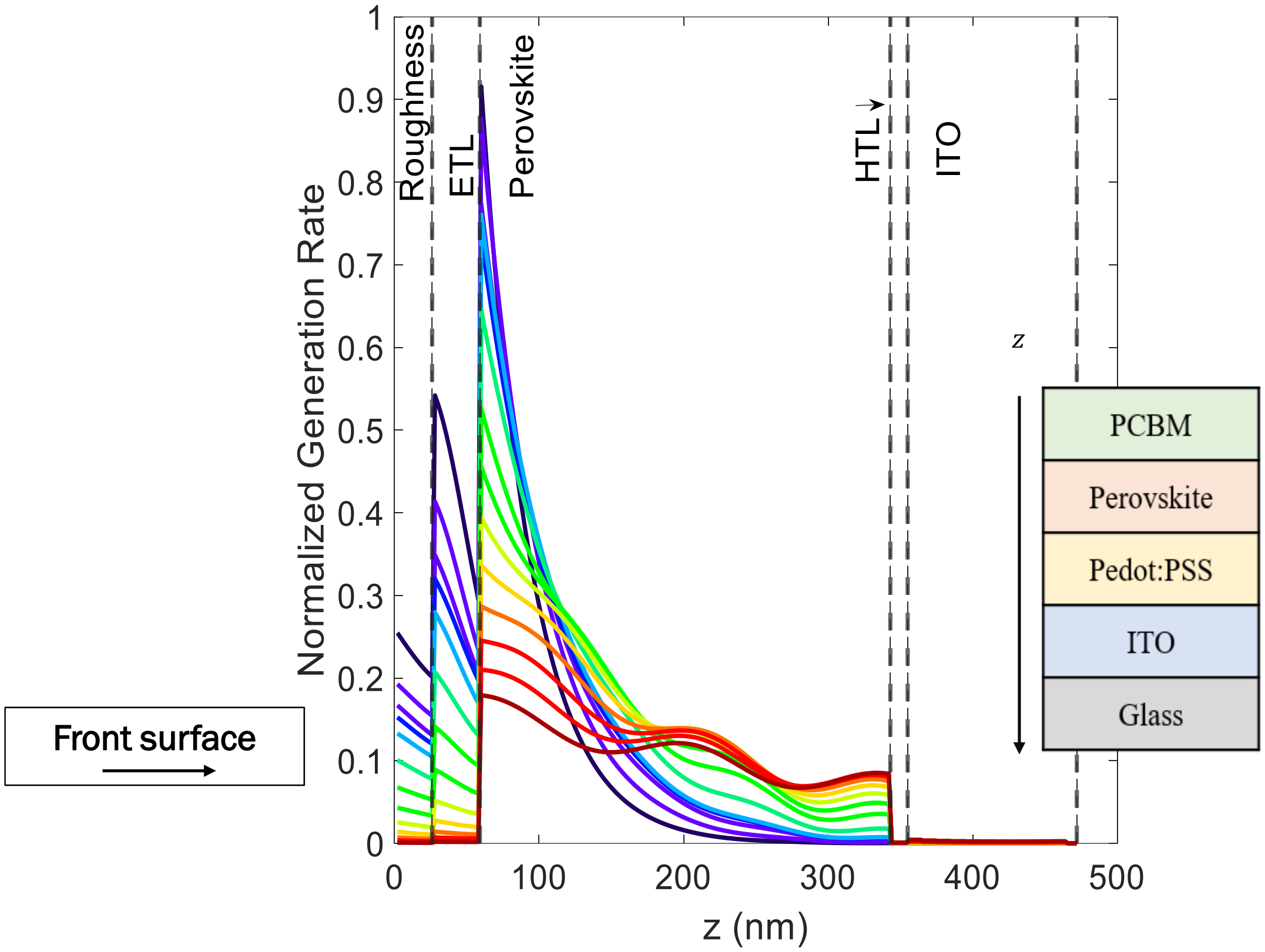

*Figure 5 - Normalized spatial photogeneration profiles of Device B, consisting of Glass (1 mm)/ITO (117 nm)/PEDOT:PSS (12 nm)/Perovskite (284 nm)/PCBM (33 nm), with a 26 nm effective-medium surface roughness layer. The color of each curve corresponds to the incident wavelength.*

### *ELE measurements*

The incident wavelength-dependent photoluminescence spectra were measured as described in the methods section. Figure 6a shows the measured PL spectra for each incident wavelength for device C. The corresponding external luminescence efficiency (ELE) spectrum was then calculated according to Eq. (2) by integrating the PL spectrum within wavelengths of 700 nm and 860 nm. Figure 6b shows the measured ELE data.

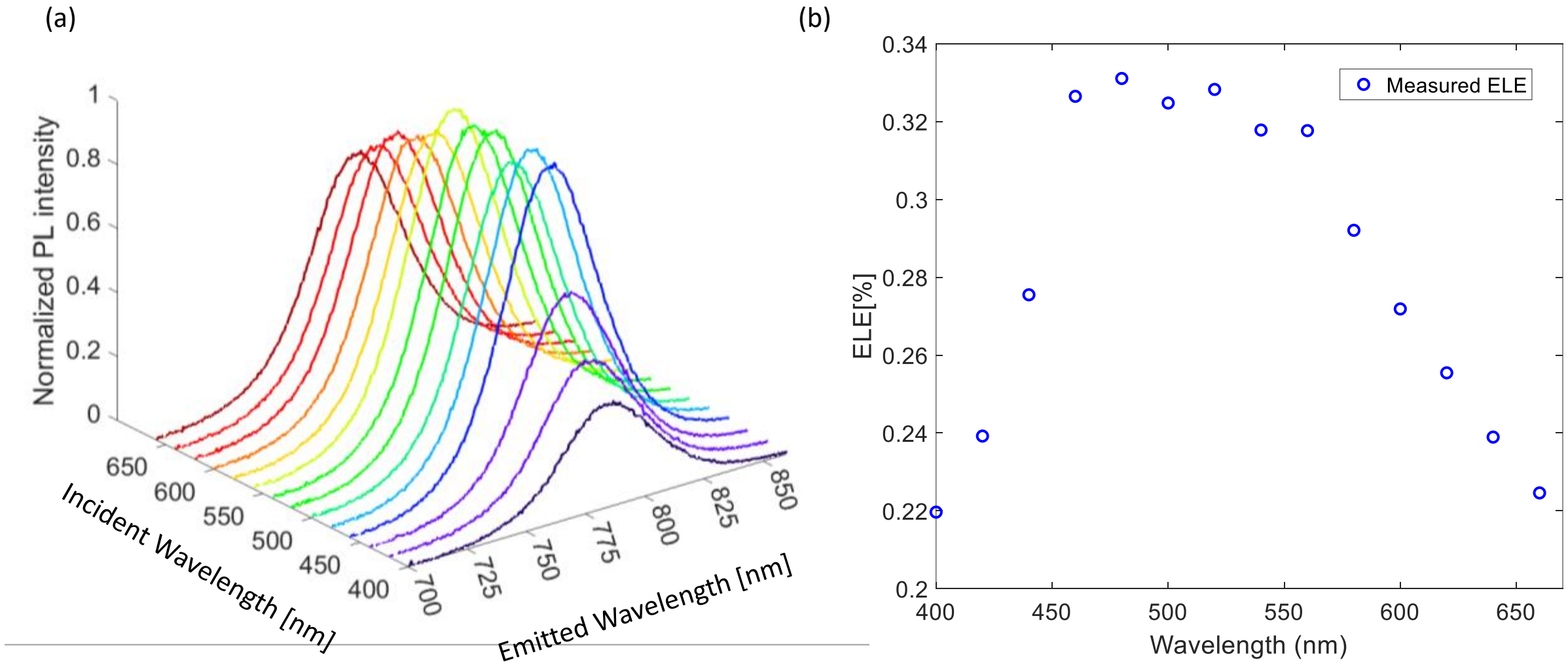

*Figure 6 - (a) Incident wavelength-dependent PL measurements for device C. The color coding matches the incident wavelength. (b) The measured incident wavelength-dependent ELE spectrum*

### *Extraction of the SELE profile*

The SELE profiles were then extracted from the measured ELE spectrum and the simulated optical generation profiles using the NNLS Tikhonov regularization framework described in the methods section. First, SELE profiles were extracted for devices A and B, both having the structure Glass/ITO/PEDOT/perovskite/PCBM.

Figure 7a shows the extracted SELE profiles of devices A and B, while Figure 7b compares their measured ELE spectra with those reconstructed using the regularization framework. The agreement between the measured and reconstructed ELE spectra demonstrates that the extracted spatial profiles reproduce the wavelength dependence of the experimental ELE.

We first examine the SELE profile of device A (red curve in Figure 7a). The SELE is negligible outside the perovskite layer. Within the perovskite, it reaches its highest value near the illuminated side of the absorber and gradually decreases with increasing depth. The SELE approaches zero near the perovskite/PCBM interface, whereas a finite SELE is retained near the perovskite/PEDOT interface. The negligible SELE in the transport layers is consistent with the perovskite being the only source of the detected PL, demonstrating agreement between the mathematically extracted SELE profile and the expected physical behavior of the device. Although optical generation occurs within the ETL (Figure 5), its contribution to the extracted SELE is negligible. This suggests that photogeneration in the ETL does not significantly contribute to the detected luminescence. One possible explanation is that charge carriers generated in the ETL recombine non-radiatively or are prevented from reaching the perovskite. Alternatively, considering the weak p-type character reported for FA/Cs mixed-cation perovskites,[29] holes transferred from the ETL into the perovskite may have little effect on radiative recombination, which is primarily limited by the minority electron population. Thus, the negligible SELE in the ETL reflects either limited carrier transfer into the perovskite or the weak contribution of transferred holes to radiative recombination.

The gradual decrease in SELE with depth is consistent with photon self-absorption: photons emitted deeper within the absorber have a higher probability of being reabsorbed before escaping the device. Similar depth-dependent behavior was previously observed in bulk GaAs, indicating that photon escape also contributes to the spatial dependence of SELE in thin-film perovskite devices.[17]

The observed difference in SELE between the two perovskite interfaces can be understood by considering the carrier selectivity of the transport layers.[28]At the perovskite/PCBM interface, the electron-selective PCBM extracts electrons, which are minority carriers in a weakly p-type absorber, reducing the carrier population available for radiative recombination and resulting in a low SELE. In contrast, the hole-selective PEDOT limits electron extraction at the opposite interface, allowing radiative recombination to persist and resulting in a finite SELE. The observed asymmetry is therefore consistent with the selective minority carrier extraction at the PCBM interface. This comparison demonstrates how SELE analysis can probe the selectivity of interfaces for electron and hole extraction.

### *Comparison of Different Devices*

Comparison of the extracted SELE profiles of devices A and B (Figure 7) reveals differences both within the bulk of the perovskite and near the perovskite/PEDOT interface. Device A exhibits higher SELE values than device B throughout most of the perovskite layer. In addition, device B shows a more pronounced reduction in SELE toward the perovskite/PEDOT interface. These differences are in correlation with lower measured ELE values for device B as shown in Figure 7b.

The higher SELE throughout the bulk of device A consistent with a longer carrier lifetime and reduced non-radiative recombination. In our previous study, we demonstrated that a longer Shockley–Read–Hall carrier lifetime results in higher bulk SELE, reflecting the greater probability of radiative recombination and external luminescence.[17] The higher bulk SELE of device A can therefore be attributed to lower bulk non-radiative recombination relative to device B.

In addition to the difference in the bulk properties, the sharper decrease in SELE near the perovskite/PEDOT interface of device B indicates an additional interface-specific loss. This behavior is consistent with enhanced non-radiative recombination and/or differences in carrier extraction at this interface. Variations in interfacial trap density and surface band bending, which are sensitive to fabrication conditions, can modify both interfacial recombination and carrier extraction and may therefore contribute to the observed difference between the devices. [30–33]

The comparison demonstrates that devices with nominally similar structures can exhibit distinct spatial distributions of luminescence losses. While conventional ELE measurements reveal a difference in the overall external luminescence efficiency, the SELE profiles further distinguish whether these differences originate predominantly from the absorber bulk or from a specific interface. SELE therefore provides spatial information that can help identify the origin of device-to-device variations in thin-film photovoltaic structures.

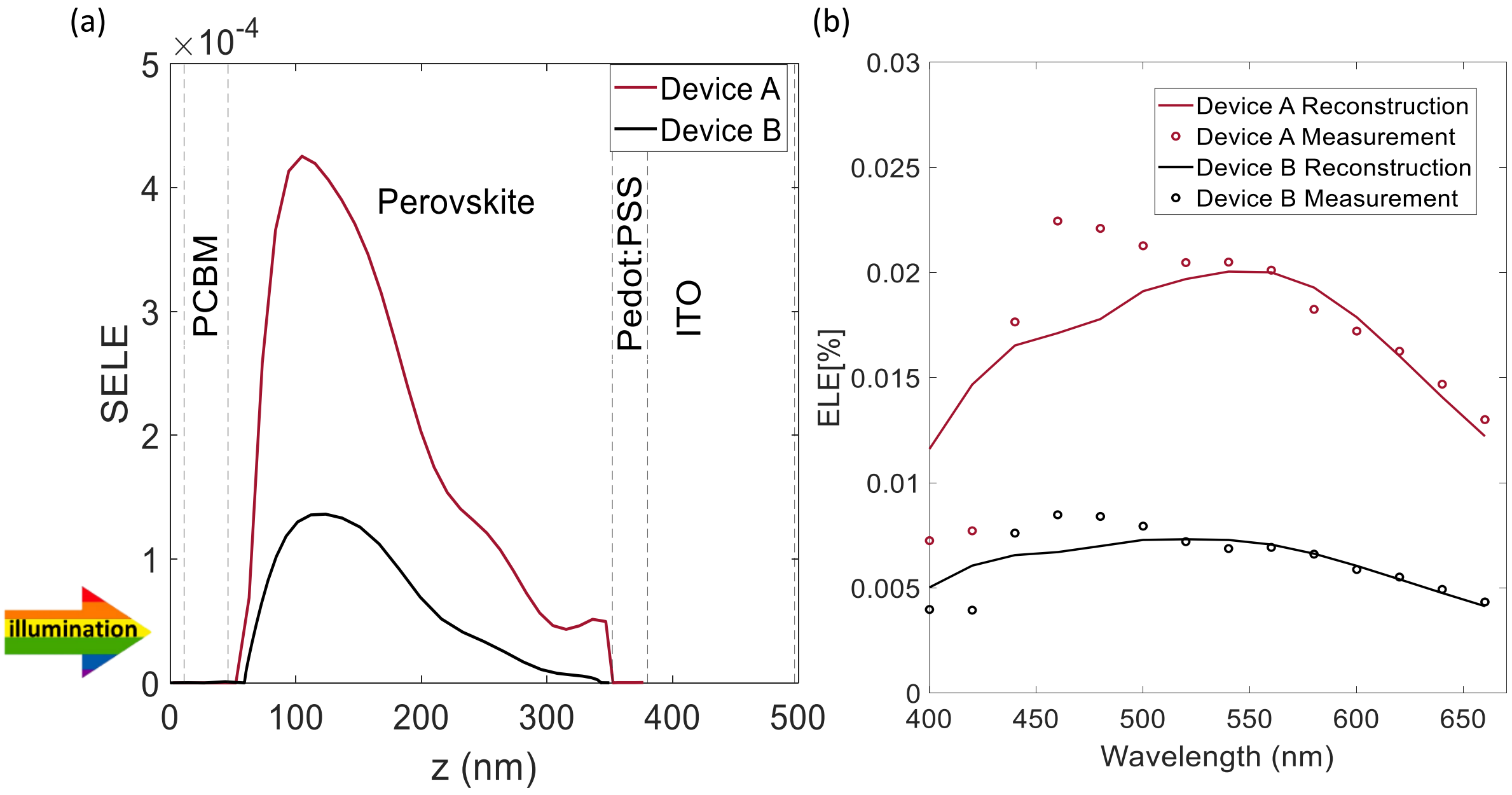

*Figure 7 - Extracted SELE profiles (a) and corresponding measured and reconstructed ELE spectra (b) for two samples with the structure Glass/ITO/PEDOT/perovskite/PCBM.*

### *Effect of the ETL Layer on the SELE Profile*

Next, we investigate the influence of the electron transport layer (ETL) on the ELE spectrum and SELE profile. Figure 8 compares Device A - complete device, with device C which is ETL free (but is identical otherwise). For direct comparison, the SELE profiles were aligned such that the front interface of the perovskite layer coincides in both structures. The perovskite thicknesses differ slightly between the two samples (306 nm for the full device and 270 nm for the ETL-free device).

The addition of the ETL layer results in more than an order-of-magnitude reduction in the ELE. This pronounced decrease is attributed to photoluminescence quenching at the ETL interface, where photogenerated electrons (the minority carriers) are efficiently extracted from the perovskite layer while holes are blocked, introducing a non-radiative pathway that competes with radiative recombination.[33]

Importantly, the SELE profiles of the two devices exhibit nearly identical spatial shapes, differing primarily by an overall scaling factor. This indicates that the quenching effect is uniform throughout the perovskite layer, implying that carriers generated across the entire absorber can reach the ETL. Such behavior is consistent with a carrier diffusion length exceeding the perovskite thickness, in agreement with previously reported values for high-quality perovskite materials.[34] If the carrier diffusion length were shorter than the perovskite thickness, only carriers generated sufficiently close to the ETL would reach the interface and recombine there. In that case, the SELE profile would exhibit a pronounced spatial gradient, with strong suppression near the ETL and progressively higher values deeper within the film. The absence of this feature supports the conclusion of efficient carrier transport across the entire layer.

Furthermore, the similarity in the spatial shape of the SELE profiles suggests that the inclusion of the ETL does not significantly modify the internal electric field or band bending within the perovskite. Any substantial change in band bending would alter the carrier collection probability as a function of depth, leading to a distortion of the SELE profile rather than a uniform scaling.

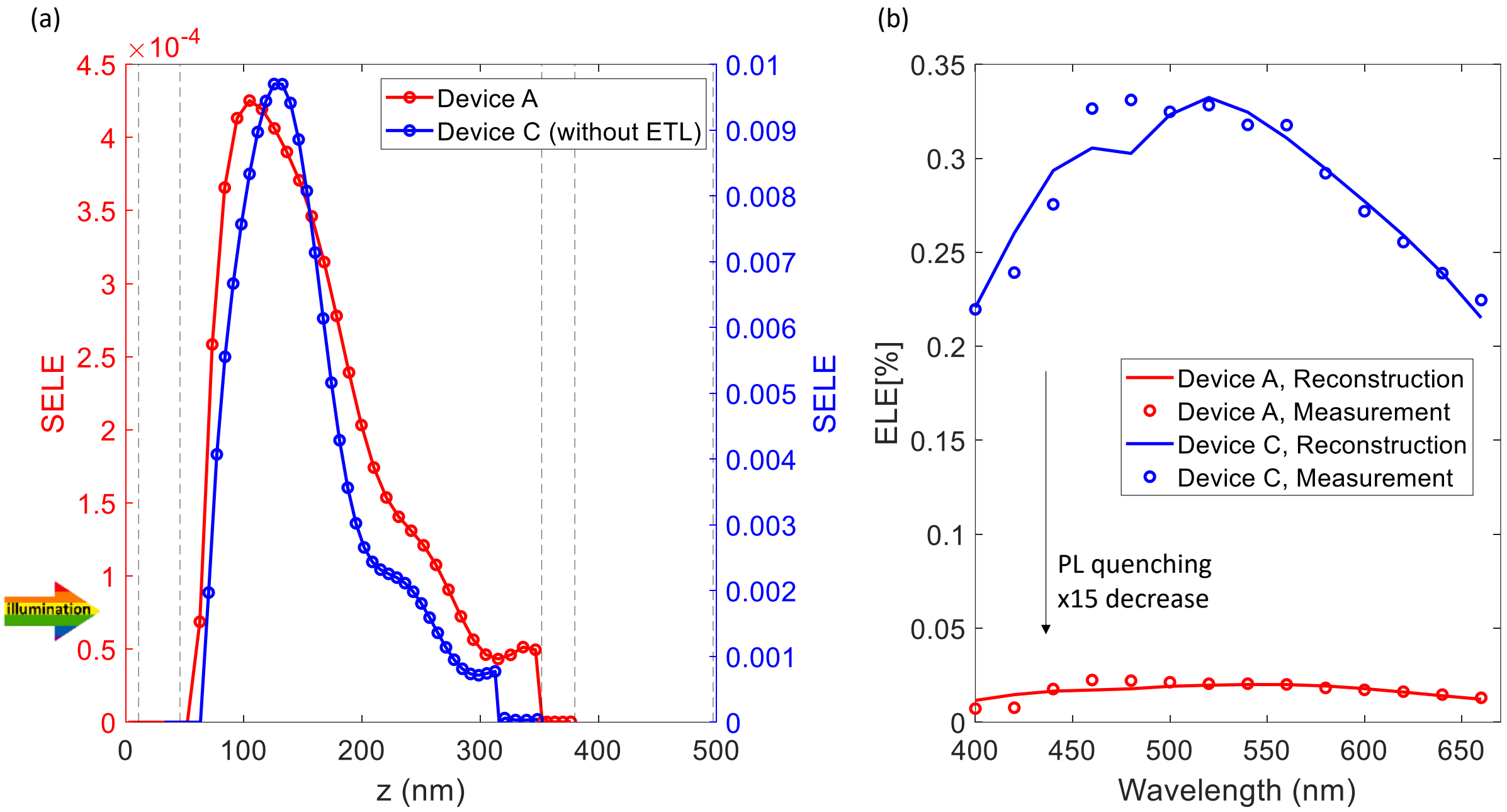

*Figure 8 - Extracted SELE profiles (A) for Device A with the structure Glass/ITO/PEDOT/perovskite/PCBM and for Device C - device with an identical structure excluding the PCBM layer. (B) The corresponding measured and reconstructed ELE spectra.*

## *Conclusions*

In this work, we demonstrate the application of spatial external luminescence efficiency (SELE) analysis to multilayer perovskite solar cells. By combining incident-wavelength-dependent ELE measurements with optical modelling, the spatial contribution of different regions within the device to the measured luminescence was extracted. This approach extends SELE analysis from the previously demonstrated bulk semiconductor system to thin-film multilayer devices, where both bulk and interfacial processes contribute to the measured response.

The extracted SELE profiles reveal distinct contributions from the perovskite bulk and its interfaces. Comparison between devices showed differences in both the magnitude and spatial distribution of the SELE, enabling bulk recombination losses to be distinguished from losses associated with specific interfaces. In particular, differences near the PEDOT:PSS/perovskite interface demonstrate the sensitivity of SELE to variations in interfacial recombination between nominally similar devices.

The effect of the electron transport layer was further examined by comparing a complete device with an ETL-free device. The addition of PCBM reduced the ELE by more than an order of magnitude, while the spatial shape of the SELE profile remained nearly unchanged. This uniform reduction indicates that carriers generated throughout the perovskite layer can reach the PCBM interface, consistent with a carrier diffusion length exceeding the absorber thickness.

These results demonstrate that SELE provides spatial information beyond the integrated response obtained from conventional luminescence measurements. By identifying whether changes in luminescence originate from the absorber bulk or from individual interfaces, SELE analysis provides a means to investigate recombination and charge-transport processes in complete thin-film device structures. The method therefore offers a framework for identifying performance-limiting regions and evaluating the effects of transport layers and interfaces in perovskite and other multilayer photovoltaic devices.

## *Acknowledgements*

We would like to acknowledge James N. Hilfiker from J. A. Woollam Co. for his significant assistance with the ellipsometry analysis. This work was partially funded by the Israeli Ministry of Energy, and by the Israel Science Foundation (grant agreement 2272/22).

## *References*

(1) Snaith, H. J. Perovskites: The Emergence of a New Era for Low-Cost, High-Efficiency Solar Cells. *Journal of Physical Chemistry Letters* **2013**, *4* (21), 3623–3630. https://doi.org/10.1021/jz4020162

(2) Zhang, W.; Eperon, G. E.; Snaith, H. J. Metal Halide Perovskites for Energy Applications. *Nature Energy*. Nature Publishing Group May 9, 2016. https://doi.org/10.1038/nenergy.2016.48

(3) Leijtens, T.; Bush, K. A.; Prasanna, R.; McGehee, M. D. Opportunities and Challenges for Tandem Solar Cells Using Metal Halide Perovskite Semiconductors. *Nature Energy*. Nature Publishing Group October 1, 2018, pp 828–838. https://doi.org/10.1038/s41560-018-0190-4

(4) Stolterfoht, M.; Wolff, C. M.; Márquez, J. A.; Zhang, S.; Hages, C. J.; Rothhardt, D.; Albrecht, S.; Burn, P. L.; Meredith, P.; Unold, T.; Neher, D. Visualization and Suppression of Interfacial Recombination for High-Efficiency Large-Area Pin Perovskite Solar Cells. *Nat. Energy* **2018**, *3* (10), 847–854. https://doi.org/10.1038/s41560-018-0219-8

(5) Kirchartz, T. High Open-Circuit Voltages in Lead-Halide Perovskite Solar Cells: Experiment, Theory and Open Questions. *Philosophical Transactions of the Royal Society A:*

*Mathematical, Physical and Engineering Sciences* **2019**, *377* (2152). https://doi.org/10.1098/rsta.2018.0286

(6) Luo, D.; Su, R.; Zhang, W.; Gong, Q.; Zhu, R. Minimizing Non-Radiative Recombination Losses in Perovskite Solar Cells. *Nat. Rev. Mater.* **2020**, *5* (1), 44–60. https://doi.org/10.1038/S41578-019-0151-Y;SUBJMETA

(7) Stavrakas, C.; Zhumekenov, A. A.; Brenes, R.; Abdi-Jalebi, M.; Bulović, V.; Bakr, O. M.; Barnard, E. S.; Stranks, S. D. Probing Buried Recombination Pathways in Perovskite Structures Using 3D Photoluminescence Tomography. *Energy Environ. Sci.* **2018**, *11* (10), 2846–2852. https://doi.org/10.1039/C8EE00928G

(8) Regalado-Pérez, E.; Díaz-Cruz, E. B.; Landa-Bautista, J.; Mathews, N. R.; Mathew, X. Impact of Vertical Inhomogeneity on the Charge Extraction in Perovskite Solar Cells: A Study by Depth-Dependent Photoluminescence. *ACS Appl. Mater. Interfaces* **2021**, *13* (10), 11833–11844. https://doi.org/10.1021/ACSAMI.0C20826

(9) Edri, E.; Kirmayer, S.; Mukhopadhyay, S.; Gartsman, K.; Hodes, G.; Cahen, D. Elucidating the Charge Carrier Separation and Working Mechanism of CH 3 NH 3 PbI 3-x Cl x Perovskite Solar Cells. *Nat. Commun.* **2014**, *5*, 1–8. https://doi.org/10.1038/ncomms4461

(10) Grave Daniel. Depth-Resolved Mapping of Charge Collection in Photovoltaic and Photoelectrochemical Systems. *Presented at the 42nd Annual Conference of the Israel Vacuum Society (IVS-IPSTA 2025), Ramat Gan, Israel, December 21, 2025.*

(11) Miller, O. D.; Yablonovitch, E.; Kurtz, S. R. Strong Internal and External Luminescence as Solar Cells Approach the Shockley-Queisser Limit. *IEEE J. Photovolt.* **2012**, *2* (3), 303–311. https://doi.org/10.1109/JPHOTOV.2012.2198434

(12) Kramarenko, M.; Ferreira, C. G.; Martínez-Denegri, G.; Sansierra, C.; Toudert, J.; Martorell, J. Relation between Fluorescence Quantum Yield and Open-Circuit Voltage in Complete Perovskite Solar Cells. *Solar RRL* **2020**, *4* (4), 1–9. https://doi.org/10.1002/solr.201900554

(13) Ross, R. T. Some Thermodynamics of Photochemical Systems. *J. Chem. Phys.* **1967**, *46* (12), 4590–4593. https://doi.org/10.1063/1.1840606

(14) Yeshurun, T.; Fiegenbaum-Raz, M.; Segev, G. Mapping Losses through Empirical Extraction of the Spatial External Luminescence Efficiency. *ACS Appl. Energy Mater.* **2024**, *7* (15), 6116–6122. https://doi.org/10.1021/ACSAEM.4C00355

(15) Al-Ashouri, A.; Köhnen, E.; Li, B.; Magomedov, A.; Hempel, H.; Caprioglio, P.; Márquez, J. A.; Vilches, A. B. M.; Kasparavicius, E.; Smith, J. A.; Phung, N.; Menzel, D.; Grischek, M.; Kegelmann, L.; Skroblin, D.; Gollwitzer, C.; Malinauskas, T.; Jošt, M.; Matič, G.; Rech, B.; Schlatmann, R.; Topič, M.; Korte, L.; Abate, A.; Stannowski, B.; Neher, D.; Stolterfoht, M.; Unold, T.; Getautis, V.; Albrecht, S. Monolithic Perovskite/Silicon Tandem Solar Cell with >29% Efficiency by Enhanced Hole Extraction. *Science (1979).* **2020**, *370* (6522), 1300–1309. https://doi.org/10.1126/science.abd4016

(16) Kim, G. Y.; Senocrate, A.; Wang, Y.; Moia, D.; Maier, J. Photo-Effect on Ion Transport in Mixed Cation and Halide Perovskites and Implications for Photo-Demixing**. *Angewandte Chemie* **2021**, *133* (2), 833–839. https://doi.org/10.1002/ange.202005853

(17) Yeshurun, T.; Fiegenbaum-Raz, M.; Segev, G. Mapping Losses through Empirical Extraction of the Spatial External Luminescence Efficiency. *ACS Appl. Energy Mater.* **2024**. https://doi.org/10.1021/ACSAEM.4C00355

(18) Santbergen, R.; Meguro, T.; Suezaki, T.; Koizumi, G.; Yamamoto, K.; Zeman, M. GenPro4 Optical Model for Solar Cell Simulation and Its Application to Multijunction Solar Cells. *IEEE J. Photovolt.* **2017**, *7* (3), 919–926. https://doi.org/10.1109/JPHOTOV.2017.2669640

(19) Bruggeman, D. A. G. Berechnung Verschiedener Physikalischer Konstanten von Heterogenen Substanzen. I. Dielektrizitätskonstanten Und Leitfähigkeiten Der Mischkörper Aus Isotropen Substanzen. *Ann. Phys.* **1935**, *416* (7), 636–664. https://doi.org/10.1002/andp.19354160705

(20) Hansen, P. C. Regularization Tools Version 4.0 for Matlab 7.3 Per Christian Hansen. **2007**, *46*, 189–194. https://doi.org/10.1007/s11075-007-9136-9

(21) Calvetti ¡, D.; Lewis ¢, B.; Reichel £, L.; Sgallari, F. TIKHONOV REGULARIZATION WITH NONNEGATIVITY CONSTRAINT. *Electronic Transactions on Numerical Analysis* **2004**, *18*, 153–173.

(22) Segev, G.; Dotan, H.; Ellis, D. S.; Piekner, Y.; Klotz, D.; Beeman, J. W.; Cooper, J. K.; Grave, D. A.; Sharp, I. D.; Rothschild, A. The Spatial Collection Efficiency of Charge Carriers in Photovoltaic and Photoelectrochemical Cells. *Joule* **2018**, *2* (2), 210–224. https://doi.org/10.1016/j.joule.2017.12.007

(23) Synowicki, R. A. Spectroscopic Ellipsometry Characterization of Indium Tin Oxide Film Microstructure and Optical Constants. *Thin Solid Films* **1998**, *313–314*, 394–397. https://doi.org/10.1016/S0040-6090(97)00853-5

(24) Tejada, A.; Braunger, S.; Korte, L.; Albrecht, S.; Rech, B.; Guerra, J. A. Optical Characterization and Bandgap Engineering of Flat and Wrinkle-Textured FA0.83Cs0.17Pb(I1-xBrx)3 Perovskite Thin Films. *J. Appl. Phys.* **2018**, *123* (17), 0–7. https://doi.org/10.1063/1.5025728

(25) Ng, A.; Li, C. H.; Fung, M. K.; Djuriŝić, A. B.; Zapien, J. A.; Chan, W. K.; Cheung, K. Y.; Wong, W. Y. Accurate Determination of the Index of Refraction of Polymer Blend Films by Spectroscopic Ellipsometry. *Journal of Physical Chemistry C* **2010**, *114* (35), 15094–15101. https://doi.org/10.1021/jp104398f

(26) Adinolfi, V.; Peng, W.; Walters, G.; Bakr, O. M.; Sargent, E. H. The Electrical and Optical Properties of Organometal Halide Perovskites Relevant to Optoelectronic Performance. *Wiley Online LibraryV Adinolfi, W Peng, G Walters, OM Bakr, EH SargentAdvanced Materials, 2018•Wiley Online Library* **2018**, *30* (1). https://doi.org/10.1002/ADMA.201700764

(27) Ball, J. M.; Stranks, S. D.; Hörantner, M. T.; Hüttner, S.; Zhang, W.; Crossland, E. J. W.; Ramirez, I.; Riede, M.; Johnston, M. B.; Friend, R. H.; Snaith, H. J. Optical Properties and Limiting Photocurrent of Thin-Film Perovskite Solar Cells. *Energy Environ. Sci.* **2015**, *8* (2), 602–609. https://doi.org/10.1039/c4ee03224a

(28) van Eerden, M.; Jaysankar, M.; Hadipour, A.; Merckx, T.; Schermer, J. J.; Aernouts, T.; Poortmans, J.; Paetzold, U. W. Optical Analysis of Planar Multicrystalline Perovskite Solar Cells. *Adv. Opt. Mater.* **2017**, *5* (18), 1700151. https://doi.org/10.1002/ADOM.201700151;JOURNAL:JOURNAL:21951071;ISSUE:ISSUE:DOI

(29) Shpatz Dayan, A.; Etgar, L. Role of Mixed-Cation Perovskites in Hole Conductor-Free Perovskite Solar Cells. *ACS Appl. Energy Mater.* **2023**, *6* (21), 11005–11011. https://doi.org/10.1021/ACSAEM.3C01857

(30) Shpatz Dayan, A.; Etgar, L. Study of Electron Transport Layer-Free and Hole Transport Layer-Free Inverted Perovskite Solar Cells. *Solar RRL* **2022**, *6* (1). https://doi.org/10.1002/solr.202100578

(31) Tress, W.; Yavari, M.; Domanski, K.; Yadav, P.; Niesen, B.; Correa Baena, J. P.; Hagfeldt, A.; Graetzel, M. Interpretation and Evolution of Open-Circuit Voltage, Recombination, Ideality Factor and Subgap Defect States during Reversible Light-Soaking and Irreversible Degradation of Perovskite Solar Cells. *Energy Environ. Sci.* **2018**, *11* (1), 151–165. https://doi.org/10.1039/C7EE02415K

(32) Hu, H.; Birkhold, S.; Sultan, M.; Fakharuddin, A.; Koch, S.; Schmidt-Mende, L. Surface Band Bending Influences the Open-Circuit Voltage of Perovskite Solar Cells. *ACS Appl. Energy Mater.* **2019**, *2* (6), 4045–4052. https://doi.org/10.1021/ACSAEM.9B00060/ASSET/IMAGES/LARGE/AE-2019-00060J_0005.JPEG

(33) Geng, X.; Liu, Y.; Zou, X.; Johansson, E. M. J.; Sá, J. Can Photoluminescence Quenching Be a Predictor for Perovskite Solar Cell Efficiencies? *Physical Chemistry Chemical Physics* **2023**, *25* (34), 22607–22613. https://doi.org/10.1039/d3cp02190d

(34) Stranks, S. D.; Eperon, G. E.; Grancini, G.; Menelaou, C.; Alcocer, M. J. P.; Leijtens, T.; Herz, L. M.; Petrozza, A.; Snaith, H. J. *Electron-Hole Diffusion Lengths Exceeding 1 Micrometer in an Organometal Trihalide Perovskite Absorber*; 2013; Vol. 342. https://www.science.org

# Supplementary Information

## S1. Reproducibility of External Luminescence Efficiency Measurements

To allow the devices to reach a steady state and obtain repeatable external luminescence efficiency (ELE) measurements, samples were illuminated with a white LED (MIGHTEX Model LCS-6500-15-22) for 90 min prior to PL data acquisition. The white LED remained ON throughout the subsequent measurements, providing a constant light bias at a fixed LED current of 20 mA.

PL spectra were then measured under monochromatic excitation in the wavelength range of 400-660 nm. The PL signal generated by the light bias alone was measured separately and subtracted from the total PL signal recorded under combined monochromatic excitation and light bias. Figure S1 shows an example of the integrated PL intensity as a function of incident wavelength for device C. The error bars represent the standard deviation of five consecutive measurement sets, each spanning the full excitation wavelength range. The small variation between repeated measurements demonstrates the high reproducibility of the measurement protocol and its suitability for SELE analysis.

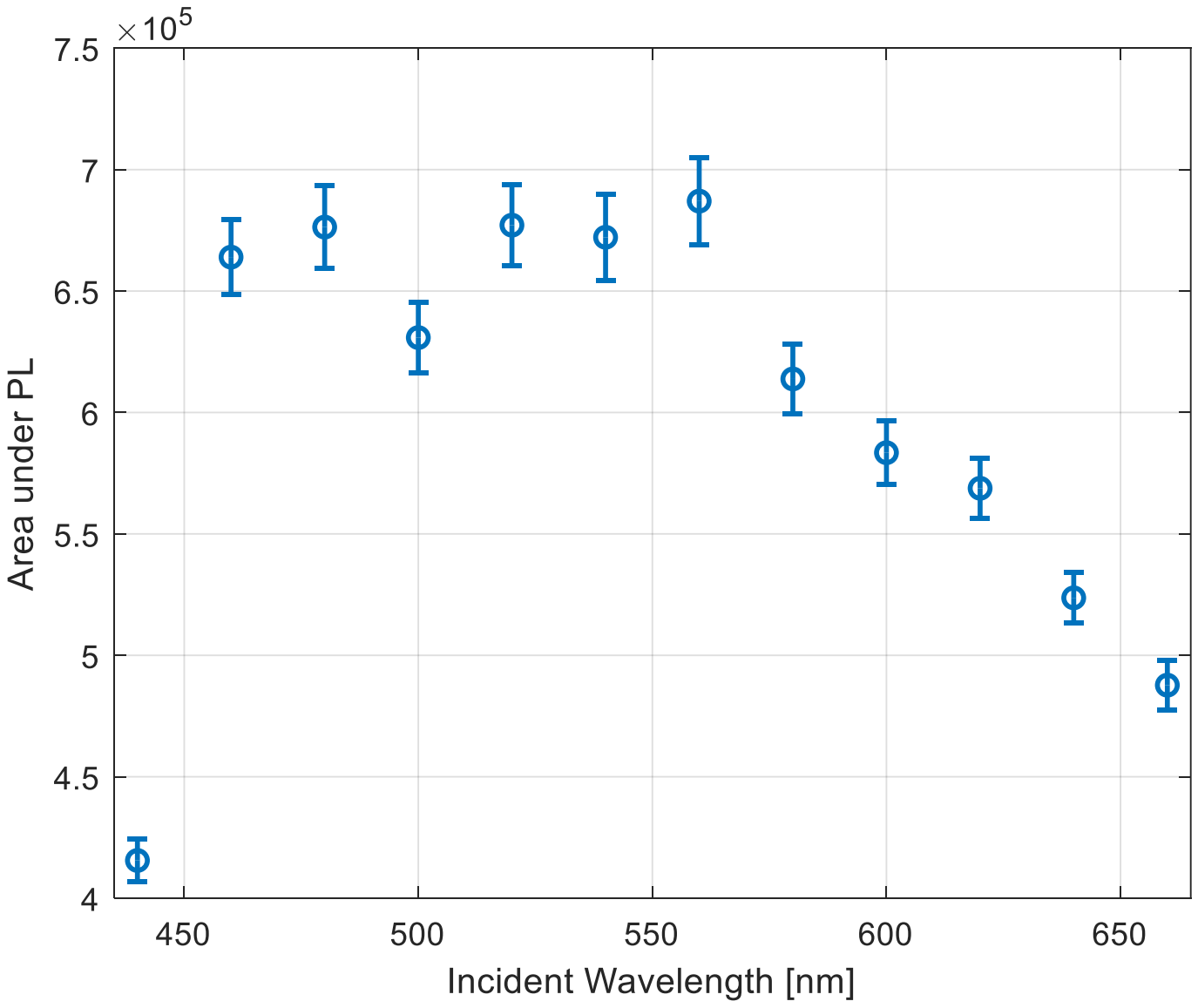

*Figure S1 - Integrated photoluminescence (PL) intensity of a Glass/ITO/PEDOT:PSS/perovskite sample versus incident wavelength. Error bars indicate the standard deviation from five repeated scans. Measurements were conducted under constant white-LED light bias following 90 min of photo-stabilization*

# S2. Influence of Spatial Discretization on SELE Reconstruction

To evaluate the robustness of the SELE reconstruction procedure, the extraction was repeated using multiple spatial discretization schemes including linear, logarithmic, and interface-enhanced meshes (with increased spatial resolution near the active layer interfaces) at different spatial resolutions.

For each mesh configuration the SELE profile was extracted using the same NNLS-Tikhonov regularization procedure described in the main text. For each mesh, the regularization parameter range was selected around the knee of the L-curve.

Figure S2 compares the SELE profiles reconstructed for device A using the different discretization schemes and spatial resolutions. Despite local variations in fine spatial features, the reconstructed SELE profiles remained qualitatively consistent across the tested meshes. In all cases, the extracted profiles reproduced the same key physical trends, including negligible SELE outside the perovskite absorber, enhanced SELE near the illuminated front region, and gradual reduction deeper within the absorber layer.

These results indicate that the extracted SELE profiles are not dominated by discretization artifacts and that the observed spatial behavior is physically meaningful.

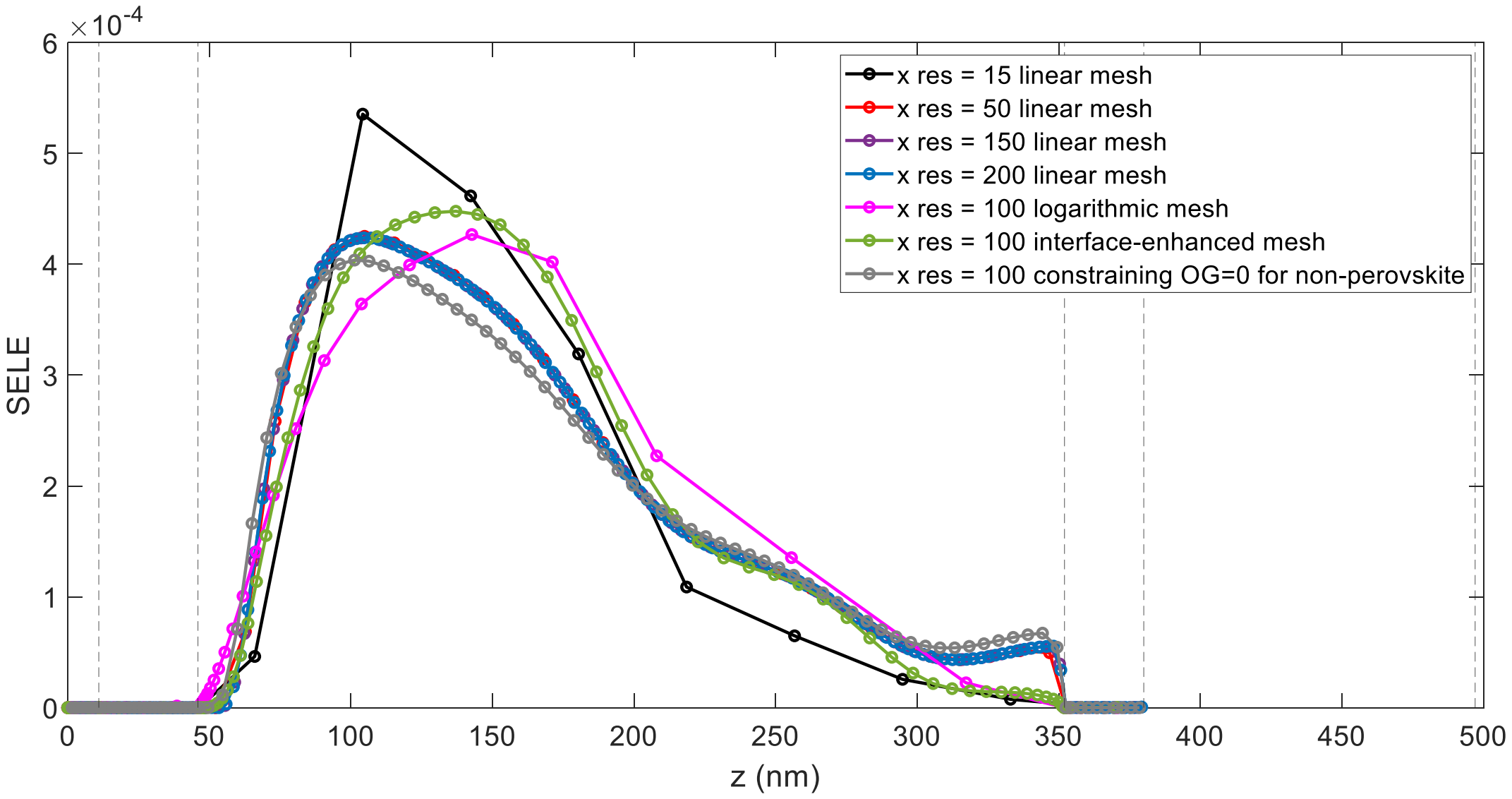

*Figure S2 - Reconstructed SELE profiles for device A using different spatial discretization schemes and resolutions, including linear, logarithmic, and interface-enhanced meshes.*